\documentclass[preprint,journal]{vgtc}
\preprinttext{\small Author's accepted manuscript. To appear in IEEE Transactions on Visualization and Computer Graphics.}
\manuscriptnote{\parbox[t]{\linewidth}{\fontsize{7}{7.6}\selectfont\raggedright\itshape\textcopyright~2026 IEEE. Personal use of this material is permitted. Permission from IEEE must be obtained for all other uses, in any current or future media, including reprinting/republishing this material for advertising or promotional purposes, creating new collective works, for resale or redistribution to servers or lists, or reuse of any copyrighted component of this work in other works.}}
\onlineid{0}

\vgtccategory{Research}

\vgtcpapertype{system}

\newcommand{\papertitle}{TraceWeaver: Multi-Level Visual Investigation of Ethereum Arbitrage from Execution Traces}
\title{\texorpdfstring{%
  \fontsize{18}{22}\selectfont
  TraceWeaver: Multi-Level Visual Investigation of\\
  Ethereum Arbitrage from Execution Traces%
}{\papertitle}}
\newcommand{\systemname}{\texttt{TraceWeaver}}

\author{%
    \authororcid{Junming Ren}{0009-0001-8683-0296},
    \authororcid{Zitong Zeng}{0009-0007-5427-6474},
    \authororcid{Zongkun Jiang}{0009-0006-0786-9587},
    \authororcid{Xuan Chen}{0000-0001-9967-3974},\texorpdfstring{\\}{ }
    \authororcid{Aaron Wiebel}{0009-0001-0943-6316},
    \authororcid{Haoyun Guo}{0009-0009-3110-798X}, and
    \authororcid{Siming Chen}{0000-0002-2690-3588}
}

\authorfooter{
  \item Junming Ren, Xuan Chen, Haoyun Guo, and Siming Chen are with the
  School of Data Science, Fudan University, Shanghai, China.
  Siming Chen, the corresponding author, is also with the Shanghai Big Data
  Joint Innovation Lab, Shanghai, China. E-mail:
  \{jmren23,xuanchen24\}@m.fudan.edu.cn;
  \{guohaoyun,simingchen\}@fudan.edu.cn.

  \item Zitong Zeng is with the Fudan International School of Finance,
  Fudan University, Shanghai, China.
  E-mail: ztceng23@m.fudan.edu.cn.

  \item \interlinepenalty=10000 Zongkun Jiang is with the School of Information Science and
  Technology, Fudan University, Shanghai, China.
  E-mail: jiangzk23@m.fudan.edu.cn.

  \item Aaron Wiebel is with the Institute for Theoretical Physics,
  University of Münster, Münster, Germany.
  E-mail: a.wiebel@uni-muenster.de.
}

\abstract{Arbitrage has become one of the most pervasive forms of Maximal Extractable Value (MEV) on Ethereum, raising growing concerns about market fairness and user welfare.
Yet most existing analyses depend on verified source code or emitted events and therefore describe what a transaction ultimately transferred rather than how the strategy was actually executed, limiting analysts' ability to examine arbitrage in unverified contracts, reverted attempts, or bot-versus-bot interactions.
We present TraceWeaver, a visual analytics approach that reconstructs cyclic atomic arbitrage behavior directly from opcode-level execution traces.
From opcodes, stack, memory, and storage, we recover token transfers and organize their execution context without relying on source code, ABIs, or emitted events.
We present this information at three coordinated levels: a token flow graph over addresses that reveals the economic outcome, a contract-level call tree that shows how the strategy is composed, and an opcode-level control flow graph that exposes the execution logic behind each step.
Linking these levels lets analysts trace an economic outcome back to the specific instructions that produced it.
Two case studies---a reverted arbitrage attempt and an arbitrage transaction involving a Uniswap v4 hook without verified source code on Etherscan---together with four expert interviews, 
show that TraceWeaver supports investigations where source code and standard event logs are unavailable, 
and yields traceable, evidence-backed explanations beyond mere transaction labeling.

}


\usepackage{booktabs}
\usepackage{float}                     
\usepackage{seqsplit}
\usepackage{mathptmx}                  
\usepackage{amsmath}                   
\usepackage{amssymb}                   
\usepackage{needspace}
\usepackage{titlesec}
\titlespacing*{\section}{0pt}{8pt}{4pt}
\titlespacing*{\subsection}{0pt}{6pt}{3pt}
\titlespacing*{\subsubsection}{0pt}{6pt}{3pt}

\AtBeginDocument{%
  \setlength{\textfloatsep}{6pt}%
  \setlength{\dbltextfloatsep}{6pt}%
  \setlength{\floatsep}{6pt}%
  \setlength{\dblfloatsep}{6pt}%
  \setlength{\intextsep}{6pt}%
  \setlength{\abovecaptionskip}{4pt}%
  \setlength{\belowcaptionskip}{0pt}%
  \captionsetup[figure]{aboveskip=4pt,belowskip=0pt}%
  \captionsetup{font={sf,scriptsize},labelfont={sf,scriptsize},labelsep=period}%
  \captionsetup[figure]{justification=raggedright,singlelinecheck=false}%
  \captionsetup[table]{justification=centering,singlelinecheck=false}%
}

\begin{document}

\teaser{
  \centering
  \includegraphics[width=\linewidth]{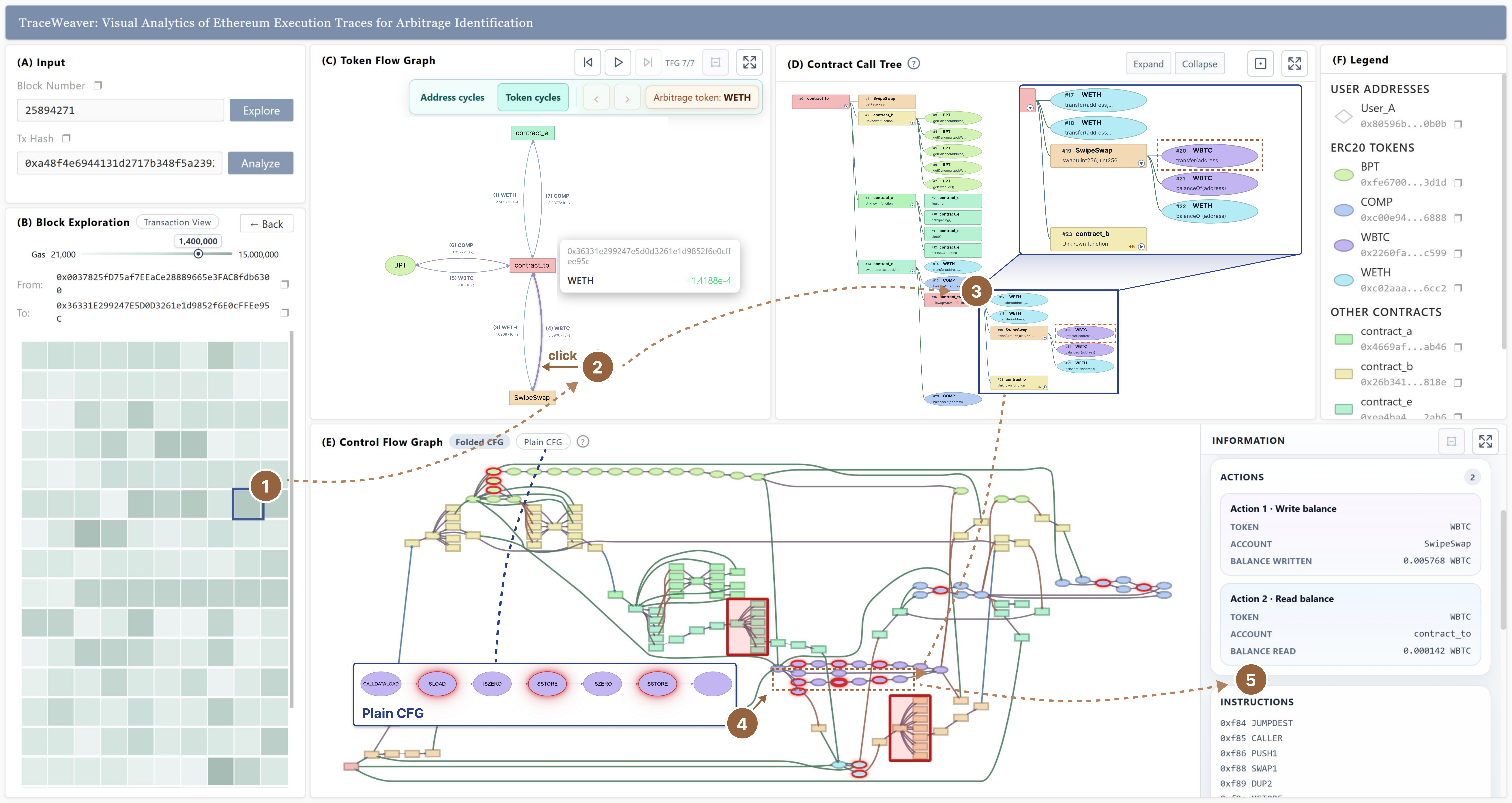}
  \caption{\systemname{} supports visual analytics of cyclic atomic arbitrage in Ethereum
transactions through three coordinated views (C--E) and two auxiliary views (B, F). (A) Input and (B) Block Exploration serve as dual entry points: analysts with a known transaction hash submit it
directly in (A), while those without a target browse recent blocks in (B), where color encodes gas attributes: average gas used per transaction for blocks, and gas limits for transactions. For the selected transaction, (C) Token Flow Graph shows token transfers and per-address balance changes, and surfaces candidate cycles at the address or token level. (D)
Call Tree conveys the nested caller--callee structure, where indices follow the execution order in which calls are invoked. (E) Control Flow Graph renders the low-level execution in two modes: a folded CFG that retains shared blocks to expose branching patterns,
and a plain CFG that instantiates shared blocks separately in execution order. Selecting a transfer in (C) highlights the contracts and basic blocks that produced it in (D) and (E), and
selecting a basic block displays its state-changing actions and opcode
instructions. (F) Legend provides a unified reference for contract types and participant addresses across all views. Circled numbers trace an analysis session.}
  \label{fig:teaser}
}

\maketitle
\Needspace*{4\baselineskip}
\section{Introduction}
\label{sec:1}

Maximal Extractable Value (MEV) refers to profits obtained by strategically
ordering, inserting, or censoring blockchain transactions
\cite{Mazorra2022,Yang2025}. On platforms such as Ethereum~\cite{buterin2014whitepaper}, MEV has become pervasive in 
Decentralized Finance (DeFi), an ecosystem that secures nearly 90 billion USD in total value locked as of September 2026~\cite{defillama_tvl}. Its effects are mixed: arbitrage can reduce price differences across decentralized exchanges, and timely liquidations can help stabilize lending protocols \cite{ethereum_mev}; meanwhile, these MEV
activities may increase network congestion and transaction fees, disadvantage ordinary users, and concentrate opportunities among actors with greater computational and infrastructural resources
\cite{demystifying2023,yang2023sokmevcountermeasurestheory,
eskandari2019soktransparentdishonestyfrontrunning,Yang2025}.

Among common MEV activities, including arbitrage, sandwich attacks, and
liquidations \cite{texonomy2025}, arbitrage is economically prominent,
accounting for approximately 86.26\% of total MEV profits during the 30 days
preceding February 22, 2026 \cite{eigenphi_mev_performance}. In this work, we
focus specifically on \emph{cyclic atomic arbitrage}. Atomicity means that the
relevant token exchanges are completed within a single transaction, whereas
cyclicity refers to a structured asset-flow pattern in which assets pass
through one or more intermediate tokens before returning to the initial token,
ideally with a net gain.

Existing MEV detection methods identify predefined patterns in cash-flow or
asset-flow structures, or learn patterns from transactions and account
interactions
\cite{Wu2024,piet2022extractinggodlsicsalt,
he2025golddigger,demystifying2023,Mecon2025,
unraveling2024,qin2022bev}. Most of these methods rely on high-level information obtained from emitted events or from contract interactions decoded with an Application Binary Interface (ABI). Although effective for recognizing known patterns and measuring their economic outcomes, such information provides limited evidence about how the underlying contracts actually execute. This limitation becomes
particularly important when contract metadata is unavailable or a transaction
reverts. Only about 0.89\% of deployed smart contracts have verified source
code on Etherscan \cite{etherscan_contracts_verified}, while reverted executions leave no events in committed transaction logs.

Execution traces preserve contract calls, instructions, and machine states,
reducing the dependence on source code, ABI metadata, and retained events.
However, their long and low-level opcode sequences are difficult to interpret
directly \cite{zhang2020txspector,GethBasicTraces}. In particular, raw changes
to stacks, memory, and storage do not explicitly reveal semantic behaviors
such as token transfers or arbitrage patterns. This leaves two coupled
challenges: reconstructing such high-level behavior from low-level execution
states, and connecting the reconstructed economic behavior to the contract
interactions and instructions that realize it while preserving traceable
evidence across these levels.

We present \systemname{}, a visual analytics system that reconstructs
high-level cyclic atomic-arbitrage behavior from Ethereum execution traces and
connects it to the underlying contract interactions and instructions.
Its linked token-flow, call, and opcode views support path decomposition
and outcome explanation in complex arbitrage executions, including those
without source code or with reverted execution.

Specifically, our contributions are summarized as follows:

\begin{itemize}

\item An opcode-level approach for cyclic atomic arbitrage analysis requiring no source code, ABIs, or emitted events.

\item A coordinated multi-level visual analysis framework that links
asset-flow cycles, contract interactions, and opcode execution for interpretable, traceable cyclic atomic-arbitrage investigation.

\item An empirical study of reverted and unverified-hook arbitrage cases, expert interviews, and transfer reconstruction reveals 958 state-unsupported Transfer events across 12 contracts and shows enhanced support for complex cyclic atomic-arbitrage analysis.

\end{itemize}

\section{Background}
\label{sec:2}

\begin{figure}[tb]
    \centering
    \includegraphics[width=\columnwidth]{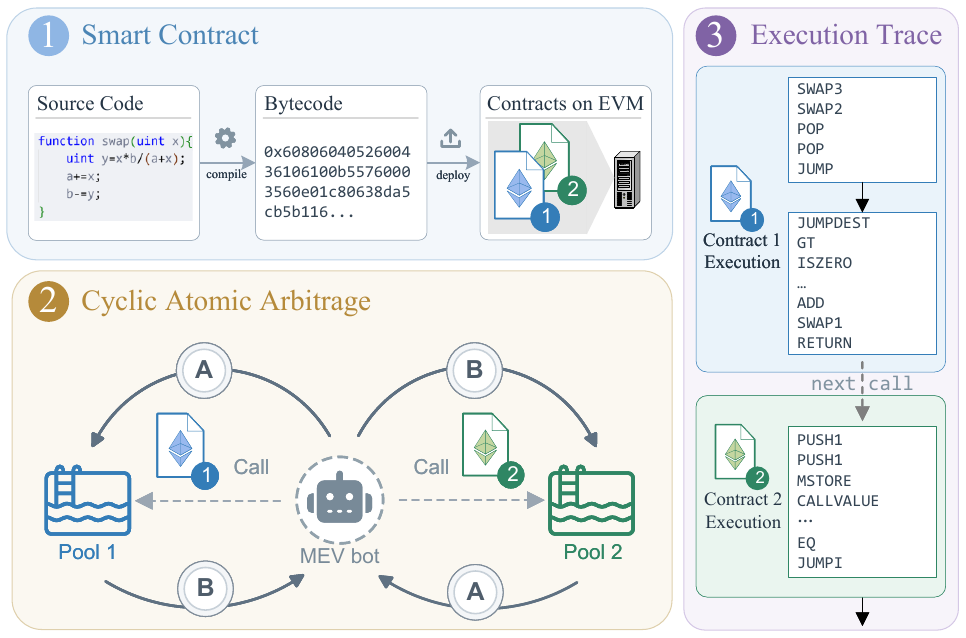}
    \caption{Cyclic Atomic Arbitrage execution on Ethereum.}
    \label{fig:background}
\end{figure}

This section introduces the background required to understand arbitrage
analysis at the execution level. Items 1--3 in Fig.~\ref{fig:background} respectively introduce smart contract execution, atomic arbitrage, and the execution trace, which records how the arbitrage was actually performed.

\subsection{Smart Contract Execution}

An Ethereum transaction is initiated by a user-controlled externally-owned account (EOA) and can either transfer assets directly or invoke a smart
contract. A smart contract is a program deployed at a blockchain address; when invoked, its code is executed by the Ethereum Virtual Machine (EVM) and
may read or update the blockchain state \cite{smartcontract,buterin2014whitepaper}. 
Complex decentralized finance
(DeFi) activities are typically carried out
through a sequence of smart contract invocations. Therefore, examining contract execution and the interactions among contracts reveals how a DeFi
transaction is performed at the execution level.

Smart contracts are commonly written in high-level languages such as Solidity and compiled into EVM bytecode. The bytecode can be disassembled
into a sequence of \texttt{(pc, opcode)} pairs, where each opcode represents a primitive operation such as arithmetic computation, storage access, or
contract invocation \cite{Gigahorse2019,ethervm}. During execution, a contract may invoke another contract. Once the callee finishes executing,
control returns to the caller, which then resumes execution after the call instruction. Repeated contract invocations therefore form a multi-level
nested execution process within a transaction.

\subsection{Atomic Arbitrage}

Atomic arbitrage exploits temporary price differences among decentralized exchanges by completing multiple token exchanges within a single transaction
\cite{texonomy2025,he2025golddigger,zhou2021defiposer}. In the cyclic forms considered in this work, an arbitrage begins with one token, passes
through one or more intermediate token types, and eventually returns to the initial token type with a net gain. Because these operations are executed
atomically, the entire sequence either succeeds or reverts together.

From the perspective of contract execution, an atomic arbitrage is commonly implemented through interactions among multiple swap or liquidity-pool
contracts, each of which typically interacts with the contracts of its input and output tokens. Atomic arbitrage can follow different execution strategies, resulting in different orders of swap-related contract calls. Examples include
ordered cyclic, reverse-ordered cyclic, and unordered cyclic arbitrage
\cite{texonomy2025}. At the economic level, these strategies share a closed asset-conversion structure within a single transaction. At the execution level, however, variations in call order and nested contract interactions
produce complex execution paths, making it difficult to connect low-level operations with the arbitrage cycle.

\subsection{Execution Trace}

Ethereum clients can replay a transaction to produce an execution trace,
which records runtime information such as opcodes, program counters, gas consumption, 
stack states, memory and storage changes in
the order in which they occur \cite{frontevasion2025}. A complete execution
trace faithfully preserves all the information from a transaction, providing a lossless low-level
record for reconstructing its execution process. However, its long sequence of opcodes and
machine states is difficult to interpret directly, and therefore requires further parsing.

Control Flow Graphs (CFGs) provide a widely used graph-based visual representation of low-level execution flow \cite{feng2016scalable}. Their nodes represent basic blocks, which are instruction sequences with a single entry and a single exit, 
while directed edges represent control transfers between these blocks, making structures such as
branches and loops more accessible \cite{allen1970control,eschweiler2016discovre}. Static CFGs describe possible paths
recovered from bytecode \cite{contro2021ethersolvecomputingaccuratecontrolflow}, whereas dynamic CFGs capture the path observed in a specific execution trace. Although dynamic CFGs are suitable for examining concrete DeFi transactions, complex multi-contract execution can still produce large graphs that are
difficult to relate to high-level behaviors, highlighting the need for further semantic analysis.

\section{Related Work}
\label{sec:3}

We review MEV detection, execution analysis, and visualization.

\subsection{Current Landscape in MEV Detection}
Early MEV detection approaches primarily rely on pattern-based identification or transaction-level heuristics, the latter also supporting the measurement of atomic DEX arbitrage \cite{qin2022bev}.
DeFiRanger constructs cash flow trees from contract calls and events and applies predefined rules to detect DeFi price manipulation attacks \cite{Wu2024}.
Piet et al. model token transfers as directed graphs and identify profitable closed-loop cycles, while also relying on contract ABI metadata \cite{piet2022extractinggodlsicsalt}.
Wang et al. incorporate real-time exchange-rate estimation to detect ordered cyclic arbitrages \cite{wang2022cyclicarbitragedecentralizedexchanges}, while He et al. extend this line of work by identifying unordered cyclic arbitrages through cycle discovery and profitability analysis \cite{he2025golddigger}.
Although these rule-based methods provide interpretable detection criteria, their reliance on handcrafted heuristics can limit flexibility. This limitation is particularly relevant to arbitrage variants involving burn--mint patterns or set-token mechanisms, both of which may not exhibit a conventional token-transfer cycle.

Alongside rule-based approaches, recent studies increasingly explore machine learning for MEV detection.
ActLifter and ActCluster extract DeFi actions from Flashbots bundle events and apply representation learning with iterative clustering to classify known and uncover new MEV types \cite{demystifying2023}.
ArbiNet uses a graph neural network (GNN) to detect arbitrage from token transfer graphs \cite{unraveling2024}.
Mecon further introduces an account-based two-layer GNN that incorporates behavioral features of user accounts to identify MEV activities \cite{Mecon2025}.
While these approaches increase modeling flexibility, their learned representations do not by themselves provide directly inspectable, transaction-level evidence of the executed contract calls and instructions. Such evidence is important in security auditing and forensic contexts, where detection results must be verified against concrete execution behavior.

Reliance on events and ABI metadata further limits analysis when these signals are unavailable.

\subsection{EVM Bytecode and Execution Analysis}
As the lowest-level representation of smart contract execution, EVM bytecode and opcodes have been widely used for security and semantic analysis. 
Bistarelli et al. provide a statistical view of opcode usage across deployed Ethereum contracts \cite{Bistarelli2020EthereumSC}. 
Static approaches further recover higher-level program structures from bytecode for decompilation, 
function-boundary recovery, vulnerability detection, and Ponzi-scheme identification \cite{Gigahorse2019,NeuralFEBI2023,Cobra2024,Ponzilens2025}. 
These approaches infer potential control-flow and semantic structures from contract code, supporting analysis of what a contract may execute.

Dynamic analysis, by contrast, examines behavior realized in concrete executions. 
TXSPECTOR encodes control and data dependencies from replayed transactions as logic relations for rule-driven attack detection, while CLUE integrates call hierarchies, dynamic CFGs, data dependencies, and asset flows into an execution property graph for automated security analysis \cite{zhang2020txspector,qin2025clue}.
EVScope combines dynamic binary analysis with backward taint tracking and clustering to uncover front-running evasion strategies, 
whereas COLLISIONREPAIR instruments bytecode to monitor storage operations and detect storage-collision vulnerabilities \cite{frontevasion2025,COLLISIONREPAIR2025}. 
However, these studies automate the analysis of specific threats rather than visually supporting arbitrage investigation.

\subsection{Blockchain and Execution Visualization}
Blockchain visualizations span ecosystems to contract execution \cite{tovanich-review}.

At the ecosystem level, MiningVis and SuPoolVisor reveal Bitcoin mining dynamics at the network and mining-pool scales, respectively, while Chen et al. support threat monitoring at Ethereum's consensus layer \cite{MiningVis,SuPoolVisor,Chen2024ConsensusLayer}. At the transaction and account levels, BitExTract analyzes the transaction patterns of Bitcoin exchanges, and SilkViser and graph-based approaches make transaction records and relationships easier to explore \cite{BitExTract,SilkViser,ChanOlmstedEth}. BitConduite and BitVis focus on account and group behavior, whereas BitConeView traces the mixing of Bitcoin flows for fraud analysis \cite{BitConduite,BitVis,BitConeView}.

Outside the blockchain domain, Extravis links structural call relations with chronological trace events, while CrossCode supports multi-level exploration by aggregating control- and data-flow information \cite{Cornelissen_2008,Hayatpur_2023}. These systems target general program comprehension rather than Ethereum transactions.

At the contract and execution levels, PonziLens+ visualizes bytecode-derived
contract behavior to reveal characteristics of Ponzi schemes \cite{Ponzilens2025}.
PrettiSmart uses source-based execution simulation to visualize function calls,
cryptocurrency flows, and state changes, whereas \systemname{} investigates
concrete transaction executions without requiring source code and further
exposes their opcode-level execution paths \cite{PrettiSmart}.
These systems target contract risks or simulated behavior.

Thus, call structures, execution sequences, hierarchical abstraction, and linked analysis are established capabilities. \systemname{} adapts them to cyclic-arbitrage investigation by organizing asset transfers around candidate cycles and linking each transfer to its concrete inter-contract calls and the corresponding Folded and Plain CFG paths.

\section{Analysis Tasks and Design Requirements}
\label{sec:problem-characterization}

\begin{figure*}[tb]
    \centering
    \includegraphics[width=\textwidth]{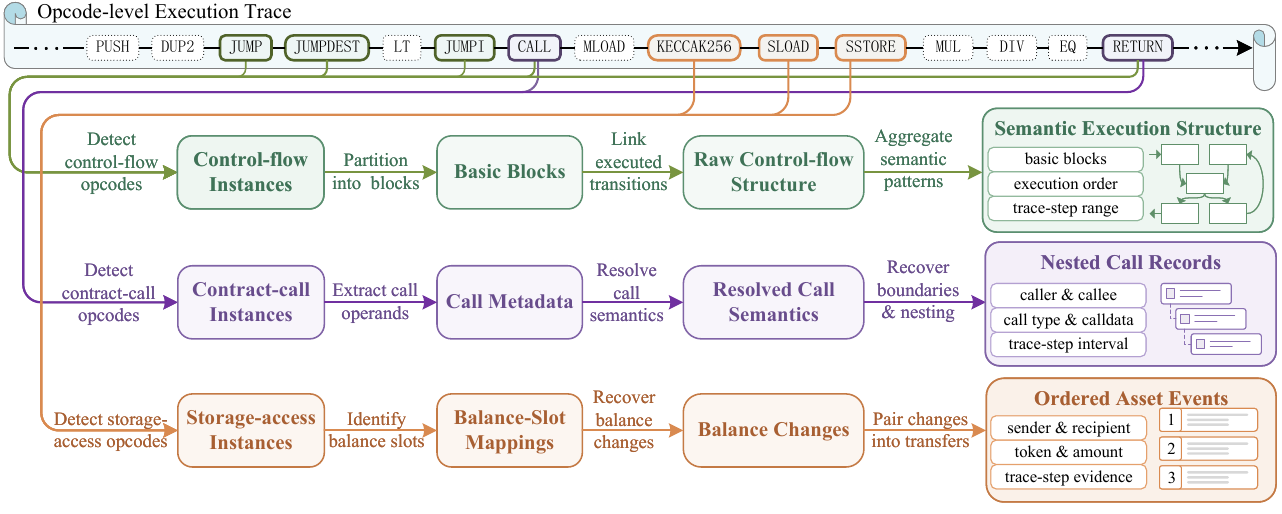}
    \caption{Trace Abstraction Method: From opcode traces to control flow, contract calls, and asset transfers.}
    \label{fig:trace-extraction}
\end{figure*}

We discussed practical workflows for investigating cyclic atomic arbitrage with
four domain experts. Three later participated in the expert study in
Section~\ref{sec:evaluation}; the fourth, denoted E0, is a senior DeFi engineer
with experience in Uniswap v4 Hooks and EVM development. Their backgrounds
span on-chain trading, MEV and arbitrage analysis, smart-contract security,
and DeFi protocol development. We asked what evidence analysts need to assess
arbitrage and where existing tools provide insufficient support. The experts
regarded existing tools as reasonably mature at detecting and labeling
arbitrage transactions. The main difficulty is therefore not obtaining a
classification, but establishing credible evidence for human analysis by
progressively examining asset flows, arbitrage paths, and their underlying
execution. From these discussions, we derived four analytical tasks.

\subsection{Analytical Tasks}
\label{sec:analytical-tasks}

\textbf{T1. Find transactions that warrant investigation.}
Analysis often starts from recent blocks rather than a known transaction hash.
The experts identified gas attributes and transaction position within a block
as cues that warrant attention.

\textbf{T2. Identify the assets transferred by a transaction.}
Analysts need to determine which assets moved, between which addresses, and in
what order. E1 regarded asset flows as primary evidence of arbitrage.

\textbf{T3. Assess whether the transfers constitute cyclic arbitrage.}
Isolated transfer records do not reveal an arbitrage path. Analysts must group
related transfers into candidate paths and inspect the order and net outcome
of each path.

\textbf{T4. Explain how the observed asset flows were produced.}
Analysts need to understand how contracts coordinated to produce the
observed transfers and outcomes, including why an attempted arbitrage reverted.
The required depth varies: some experts focus on how contract calls are
organized, whereas others proceed to specific instructions.

These tasks describe an analytical process from finding candidates to
explaining their execution, but completing them remains labor-intensive. For
T3, E1 observed that existing tools typically provide only labels or outcomes;
when asset flows are complex, manually reconstructing cyclic arbitrage paths
is cumbersome. For T4, E0 noted that common arbitrage-analysis tools do not
directly link asset flows to execution evidence, forcing analysts to use
low-level transaction-auditing tools to trace calls and instructions. 

\subsection{Design Requirements}
We derived four design requirements to support these tasks.
\label{sec:design-requirements}

\textbf{R1. Enable contextual candidate screening.}
To support T1, the system should present recent blocks and their transactions
with gas and detector-label cues while retaining their order.

\textbf{R2. Recover execution-grounded asset movements.}
To support T2, the system should recover ordered asset transfers and net
balance changes from opcode execution rather than rely on potentially absent
event logs or ABI-decoded calls, so that unverified contracts and reverted
executions remain analyzable.

\textbf{R3. Support path-level arbitrage verification.}
To support T3, the system should group transfers into candidate cycles and
expose their order and net balance changes, allowing analysts to verify
multiple, unprofitable, or failed paths independently.

\textbf{R4. Link asset flows to multilevel execution evidence.}
To support T4, the system should connect each asset transfer to nested and
ordered contract calls and to the instructions that produced it, allowing
analysts to locate relevant evidence without traversing the full trace.

\section{Data Abstraction}
\label{sec:trace-abstraction}

To meet the design requirements, we obtain block and transaction overviews from on-chain data and recover three interrelated forms of information from execution traces: asset transfers in execution order, nested inter-contract calls, and opcode execution aggregated into semantic units. Fig.~\ref{fig:trace-extraction} summarizes how a trace is transformed into these linked representations while retaining trace-step provenance. To support reproducibility, we publicly release the implementation of our trace reconstruction pipeline and visual analytics system~\cite{traceweaver_code}.

\subsection{Block and Transaction Overview}
\label{sec:block-transaction-data}

To support contextual candidate screening (R1), the system provides analysts with two types of cues: gas and positional information, and candidate labels from a fast screening tool.

First, the system reads recent blocks and their transactions from an Ethereum node, including transaction counts, gas attributes, and base fees, while preserving block order and transaction inclusion order. The overview includes average gas usage per transaction within each block and each transaction's gas limit.

Gas attributes provide a resource-oriented entry point for exploratory inspection, while transaction position supplies within-block context. In particular, a transaction's gas limit is a budget rather than its actual consumption; neither a high limit nor a particular position establishes arbitrage. Analysts can begin with detector-labeled candidates and combine gas and position to explore beyond detector coverage, as observed in Section~\ref{sec:evaluation}. These cues guide attention rather than rank arbitrage likelihood.

Second, we use Flashbots' \texttt{mev-inspect-py}~\cite{flashbots2021mevinspect} to mark candidate arbitrage transactions. We use these labels as starting points for candidate exploration rather than as ground-truth classifications. We did not independently evaluate the detector's precision or recall. Its predefined rules and reliance on supported contract information and swap patterns restrict coverage of complex arbitrages and unsupported protocols such as Uniswap v4. Labels therefore prioritize candidates for verification; unlabeled transactions remain explorable.

\subsection{Trace Partitioning and Semantic Aggregation}
\label{sec:dynamic-cfg}

To support instruction-level evidence inspection (R4), we recover semantic execution units from the transaction trace.

We disassemble contract bytecode into \texttt{(PC, opcode)} sequences and partition them into basic blocks at control-flow boundaries, including jumps, calls, returns, and abnormal terminations. We then map each trace step to its corresponding basic block and connect the blocks in execution order, constructing an initial dynamic CFG that contains only the path exercised by the transaction. Basic blocks serve as nodes in this graph; repeatedly executed paths interweave at shared nodes, forming a complex network topology. To reduce structural complexity and increase semantic granularity, the system uses these topological characteristics to fold related basic blocks into semantic units.

\begin{figure}[tb]
    \centering
    \includegraphics[width=\columnwidth]{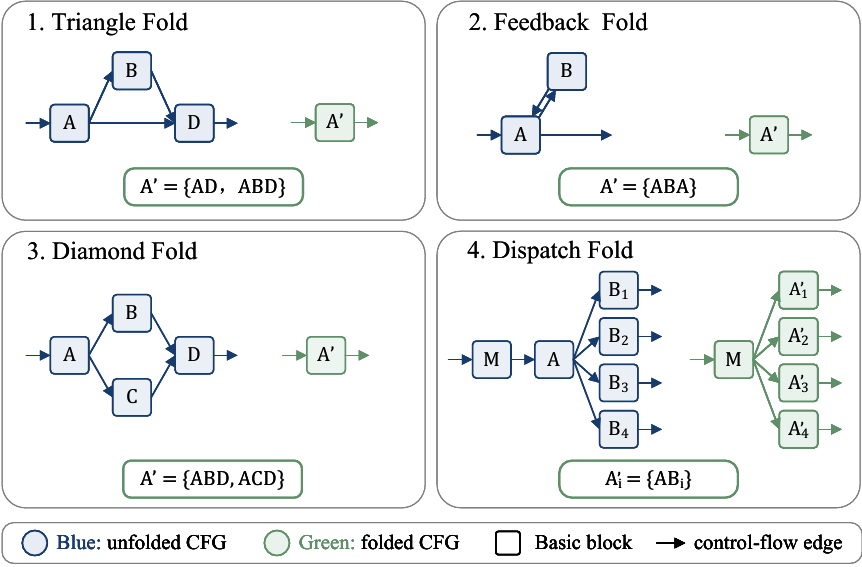}
    \caption{CFG folds: Triangle, Feedback, Diamond, and Dispatch.}
    \label{fig:fold_pattern}
\end{figure}

The system first merges linear chains that contain only deterministic computations and then identifies and folds the Triangle, Feedback, Diamond, and Dispatch structures shown as items 1--4 in Fig.~\ref{fig:fold_pattern}, respectively. Triangle typically corresponds to single-branch conditional execution with a bypass, Feedback to a loop or repeated check, Diamond to reconvergence after an if--else branch, and Dispatch to function selection or multiway branching. These structures indicate possible source-level semantics but do not map one-to-one to particular source constructs. Semantic anchors bound the folding process: asset-state updates, value-carrying calls, cross-contract calls, loops, and abnormal terminations remain atomic, preserving event order and trace-step mappings. This folded graph forms the Folded CFG; the Plain CFG is subsequently derived by instantiating its shared blocks separately by trace occurrence, retaining the structural folding.

\subsection{Inter-Contract Call Extraction}
\label{sec:call-tree}

To explain contract coordination (R4), we recover nested inter-contract calls and their execution order.

The system locates contract-call instructions such as \texttt{CALL}, \texttt{DELEGATECALL}, 
and \texttt{STATICCALL} in the execution trace and parses the stack and memory at each call site to recover the target address, ETH value, and raw calldata. 
It then extracts the first four bytes of calldata as the function selector and attempts to match it to a function signature using public signature information. 
This matching only assists interpretation and does not participate in the core analysis. 
Finally, the system tracks execution depth across call and return boundaries to recover the nesting and temporal order of invocations.

\subsection{Asset Transfer Recovery}
\label{sec:token-flow}

To support asset recovery (R2) and path-level verification (R3), we extract ordered asset events and net balance changes.

To reduce reliance on event logs and ABIs, the system recovers token transfers directly from state reads and writes in the execution trace. For ERC-20 contracts that store balances in a conventional \texttt{mapping(address => uint256)}, the system parses \texttt{KECCAK256} operations together with their stack and memory data to map account addresses to balance slots. It then compares the old value read by \texttt{SLOAD} with the new value written by \texttt{SSTORE} for the same slot to derive the corresponding account's token balance change.

The system also handles two common cases to prevent erroneous balance matching. For contracts that separate proxy and logic components, it uses the storage context of \texttt{DELEGATECALL} to attribute state reads and writes to the calling contract that owns the storage rather than to the logic contract whose code is executed. For ERC-20 allowances stored in nested owner--spender mappings, the system uses the multi-level \texttt{KECCAK256} structure to distinguish them from balance slots, preventing allowance updates from being misidentified as asset transfers.

The system pairs equal and opposite balance changes for the same token into transfers, while retaining unmatched changes as potential mint or burn events. ETH transfers are recovered from calls carrying a nonzero \texttt{value}. The result is a sequence of asset events in execution order, together with the net balance change of each address.

\subsection{Cross-Level Trace Mapping}
\label{sec:cross-level-provenance}

To link asset flows to multilevel execution evidence (R4), we map asset events to the calls and semantic execution units that produced them.

A transfer cannot be linked to the call that produced it by contract name, because the same contract is often invoked several times, nor by order, because the legs of one cycle often execute in nested callbacks rather than one after another. 
The system therefore uses trace steps as a common index across the three abstraction levels.
Each semantic execution unit records the range of trace steps it contains; 
each call record covers the step interval from invocation to return or termination; 
and each asset event points to the state-read and state-write steps from which the transfer is recovered. 
Based on containment and overlap among these trace-step ranges, 
the system links the three abstraction levels together, linking high-level results to execution evidence.

\section{Visual Analytics}
\label{sec:visual-analytics}

\begin{figure*}[tb]
    \centering
    \includegraphics[width=\textwidth]{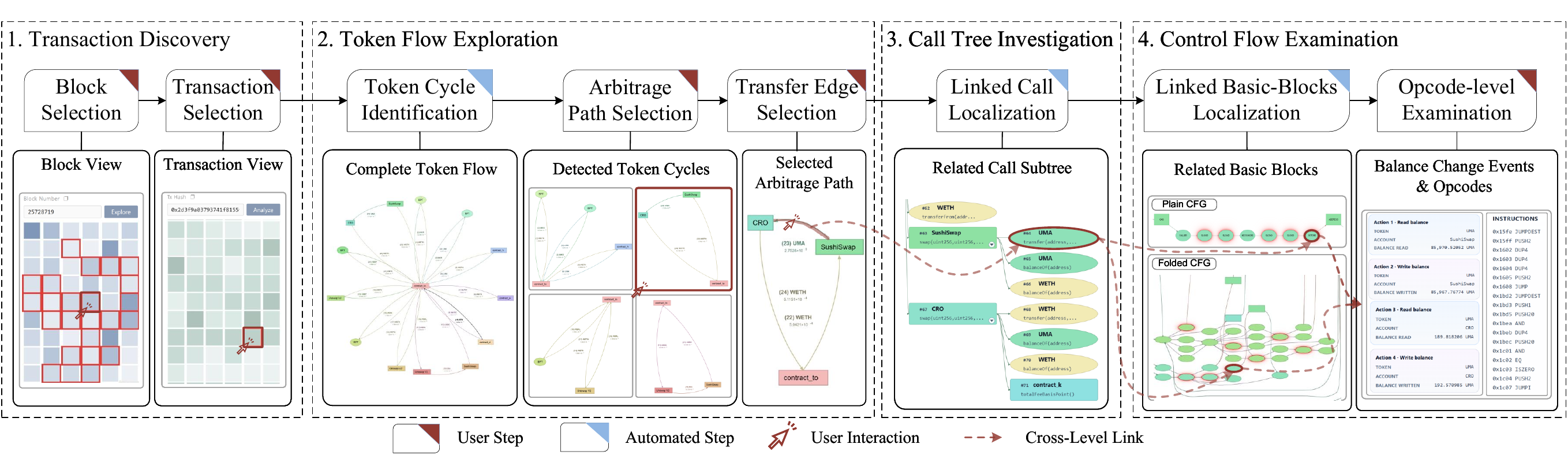}
    \caption{\systemname{}’s analysis workflow for a transaction containing multiple arbitrage paths. Analysts select an individual path and trace its asset transfers to the corresponding contract calls and basic blocks through coordinated views.}
    \label{fig:analysis-workflow}
\end{figure*}

\systemname{} visualizes the three semantic levels extracted in Section~\ref{sec:trace-abstraction} 
through three coordinated views: the Token Flow Graph (TFG), the Call Tree (CT), and the Control Flow Graph (CFG).
Two auxiliary views, Block Exploration and Legend, complement the analysis by providing the analysis entry point and the shared visual reference, respectively. 
Together, these views help analysts identify arbitrage behaviors and provide traceable evidence for investigation.
Fig.~\ref{fig:teaser} provides an overview of the interface for analyzing one transaction. Fig.~\ref{fig:analysis-workflow} illustrates the analysis workflow for a different transaction containing multiple arbitrage paths, with one path selected for inspection. Items 1--4 respectively summarize transaction discovery, token-flow exploration, call-tree investigation, and control-flow examination.

\subsection{Block Exploration View}
\label{sec:block-exploration}

\begin{table*}[tb]
    \centering
    \caption{Analytical tasks and requirements mapped to visual cues, verification steps, and evaluation evidence.}
    \label{tab:req-cue-check}
    \footnotesize
    \setlength{\tabcolsep}{3pt}
    \renewcommand{\arraystretch}{1.05}
    \resizebox{\textwidth}{!}{%
    \begin{tabular}{@{}cclllll@{}}
        \toprule
        \textbf{Task} & \textbf{Req.} & \textbf{View} & \textbf{Visual cue} & \textbf{Reading} & \textbf{Analytical check} & \textbf{Eval. evidence} \\
        \midrule
        T1: Find candidates & R1: Screen & Block (\S\ref{sec:block-exploration}) & Label; intensity/order & Candidate & Inspect linked views & Expert exploration \\
        T2: Identify transfers & R2: Recover & TFG (\S\ref{sec:tfg-view}) & Direction/color/order & Asset flow & Trace to calls/storage & Fig.~\ref{fig:failed-tx}-1, \ref{fig:multi-path-hook}-1, \ref{fig:likert}-Q1 \\
        T3: Assess arbitrage & R3: Verify & TFG (\S\ref{sec:tfg-view}) & Petal/highlighted cycle & Arbitrage path & Check order/net return & Fig.~\ref{fig:failed-tx}-1, \ref{fig:multi-path-hook}-1, \ref{fig:likert}-Q1,Q4 \\
        T4: Explain execution & R4: Link & CT (\S\ref{sec:ct-view}) & Nested/repeated subtrees & Coordination & Check call sequence/details & Fig.~\ref{fig:failed-tx}-2, \ref{fig:multi-path-hook}-2, \ref{fig:likert}-Q2 \\
        T4: Explain execution & R4: Link & CFG (\S\ref{sec:cfg-view}) & Highlighted branches/events & Logic/failure & Inspect opcodes/branches & Fig.~\ref{fig:failed-tx}-3, \ref{fig:multi-path-hook}-3, \ref{fig:likert}-Q3 \\
        \bottomrule
    \end{tabular}
    }
\end{table*}

The Block Exploration View presents the block and transaction overview from Section~\ref{sec:block-transaction-data} to support candidate discovery. We use a compact grid of equal-sized square cells to display many blocks at once, ordered chronologically from the upper left to the lower right. Selecting a block opens a transaction grid with the same design, preserving transaction inclusion order. This arrangement retains temporal and positional context while enabling rapid scanning.

Heatmap color intensity encodes the corresponding gas attributes defined in Section~\ref{sec:block-transaction-data}, with logarithmic scaling for transaction cells. Dark cells and local color contrasts draw attention to relatively high values. Transactions identified by the detector as potential arbitrage and blocks containing these transactions are outlined in red. Using borders keeps candidate markings distinct from the fill colors. Hovering reveals details; selecting a transaction opens the linked views.

\subsection{Legend View}
\label{sec:legend-view}

The Legend View provides shared encodings for the entities in the three trace abstractions. Nodes are assigned a shape by address type and, for contracts, a color. Rectangles represent ordinary contracts, ellipses represent tokens, and diamonds represent non-contract addresses. The color is drawn from a 36-color palette in order of first execution and stays the same across views. As colors can become hard to distinguish in complex transactions and repeat beyond 36 contracts, the text labels on TFG and CT nodes identify each contract, and the Legend pairs each name with its address.

Edges are encoded per view. TFG edges take the color of their token and carry its symbol in their labels, while CT and CFG edges are colored by call type and control-flow type, respectively, which each of these two views explains in an in-view legend. The CT also draws reverted calls as dashed edges. Cross-view linking is resolved from addresses and trace steps, so highlighting does not depend on color.

\subsection{Token Flow Graph View}
\label{sec:tfg-view}

The TFG View presents the ordered asset events and net balance changes recovered in Section~\ref{sec:token-flow}, providing the high-level entry point for validating asset-level behavior. It organizes recovered asset events as a node--link diagram. Nodes represent addresses involved in asset transfers, while directed edges represent token transfers in execution order. Edge direction shows the flow from sender to recipient, color identifies the transferred token, and labels show the amount and execution order. Mint and burn events use line styles distinct from ordinary transfers. Because raw amounts are not comparable across token scales, mapping them to edge width or opacity could mislead. We instead retain exact labels and use structural features to support path-level judgment, reducing repeated value comparisons.

Atomic arbitrage often forms one or more closed paths around the same bot. These paths can overlap in a generic force-directed layout. We therefore designed a petal layout for arbitrage transactions. It places the candidate bot at the center and arranges distinct cycles around it. A single arbitrage cycle forms one petal. Multiple swap cycles that share the same central bot form a figure-eight or multi-petal structure. These shapes provide topological cues for finding potential arbitrage paths.

To determine whether a transaction constitutes arbitrage, analysts progressively narrow their focus in the TFG. \systemname{} supports this process in two stages. First, it detects address cycles formed by transfers and hides non-cycle edges, exposing the petal structures and potentially closed flows. It then treats these address cycles as search units and applies Uniform-Cost Search to find a token-flow cycle composed of the fewest address cycles. Tokens with nonzero net balance changes are marked. When an analyst selects a result, the system highlights the corresponding arbitrage path and hides the other cycles. Node tooltips provide the net balance changes needed to verify the path. Path extraction requires token closure, not positive returns: a path returning to its initial token with a smaller amount is retained as a loss-making attempt. Multiple paths can therefore be inspected independently within one transaction. These results reduce a transaction to a few candidate cycles, but whether a candidate reflects arbitrage remains the analyst’s judgment, and other asset flows stay open to exploration.

\subsection{Call Tree View}
\label{sec:ct-view}

The CT View presents the nested call records extracted in Section~\ref{sec:call-tree} to explain the contract coordination behind asset events. The system organizes nested call records as a hierarchical tree. Each node represents one call frame, parent--child relationships encode call nesting, and sibling order preserves the actual execution sequence. Node positions use a custom deterministic left-to-right hierarchical layout: call depth sets the horizontal layer, while a depth-first traversal places leaves vertically in invocation order and aligns each parent with its first visible child. This design exposes call depth and temporal order while keeping repeated calls to the same contract as separate nodes. Nodes initially show only contract names. Clicking reveals the caller, callee, call type, selector, and calldata. Analysts can collapse irrelevant subtrees.

Once call records are arranged as a tree, local topology begins to reveal contract behavior. A rectangular contract node with several elliptical token children indicates sequential calls to multiple token contracts, possibly for queries or transfers involving different tokens. Such a contract may be a swap pool. When a contract near the top of the tree connects to several of these subtrees, it may be a strategy contract that coordinates multiple swaps or other DeFi operations.

To reconstruct how an arbitrage strategy was executed, analysts start from a candidate coordinating contract, follow its token-call subtrees to examine the sequence of operations, and inspect individual call details to check the inferred roles. This process also supports investigating contracts without verified source code.

\subsection{Control Flow Graph View}
\label{sec:cfg-view}

The CFG View presents the semantic execution units constructed in Section~\ref{sec:dynamic-cfg} to support low-level verification of an interpretation. Building on topology-based basic-block aggregation, the system connects blocks with directed control-flow edges to construct a transaction-specific CFG. It provides two organizations, both positioned with Graphviz's left-to-right layered \texttt{dot} layout and grouped into contract clusters. The Folded CFG retains shared blocks across repeated executions and folds local structures into semantic units, making the overall branching, loop, and call topology easier to inspect. The Plain CFG is derived from this folded graph by instantiating shared blocks separately for their trace occurrences and arranging the instances in trace-step order. It therefore exposes the execution sequence without undoing the structural folding, which supports tracing calls, returns, and abnormal terminations. Switching modes preserves the selected basic block.

Semantic folding creates recognizable branching execution patterns in local control flow. For example, a large multi-branch structure connected through Dispatch may also contain consecutive Automated Market Maker (AMM) arithmetic and constraint-checking opcodes, such as \texttt{MUL}, \texttt{DIV}, \texttt{LT}, \texttt{GT}, and \texttt{EQ}. Together, they form a local structure associated with AMM computation. This structure brings evidence of swapping, pricing, or slippage checks that was previously scattered across multiple basic blocks into one local topology.

To determine whether low-level execution supports a strategy interpretation, analysts first locate relevant regions in a complex control-flow structure and then inspect their opcodes and semantic events. CFG nodes are initially unlabeled. The system highlights the candidate AMM-related regions using topological and opcode conditions, identifies the executing contract through node color, and marks token events or abnormal terminations with an additional border. These encodings guide analysts to the relevant blocks, where some interpretation remains theirs. Blocks show opcodes and balance reads and writes but omit raw stack values to keep the view focused on token behavior and reduce low-level interpretation demands; operand-level verification requires consulting the raw trace.

\subsection{Cross-View Coordination}
\label{sec:cross-view-coordination}

The system coordinates user selections through the cross-level trace mappings established in Section~\ref{sec:cross-level-provenance}, which are computed once during preprocessing and reused by every selection. Selecting a TFG edge expands only the ancestors of its CT frame, highlights the frame and CFG node, and de-emphasizes unrelated content. Selecting a CT node further focuses the CFG on the region covered by that call. Clicking a CFG node reveals its low-level execution details. To follow transfers in execution order, a playback control in the TFG advances one transfer at a time while the CT and CFG show only what has executed so far. These linked interactions form a visual path from asset transfers through contract calls to low-level execution.

Table~\ref{tab:req-cue-check} maps the tasks and requirements in
Section~\ref{sec:problem-characterization} to their visual support,
analytical checks, and evaluation evidence.

\section{Evaluation}
\label{sec:evaluation}

We evaluate \systemname{} through two case studies and expert interviews. We selected a reverted arbitrage attempt and a transaction with multiple paths yielding positive pre-fee returns through an unverified hook; analysis starts from known hashes to assess joint TFG, CT, and CFG analysis. The interviews assess system usability and analytical utility, including candidate discovery through open exploration.

\subsection{Case Studies}

\subsubsection*{Reverted Arbitrage Transaction}

Transaction \texttt{0x0bc99...28b6f} ultimately failed after triggering a \texttt{REVERT}. Because ERC-20 events are also rolled back with the transaction, event-based arbitrage detection methods cannot reliably recover the token flows executed before the failure. In contrast, \systemname{} reconstructs these transient transfers directly from the execution trace.

\begin{figure}[tb]
    \centering
    \includegraphics[width=\columnwidth]{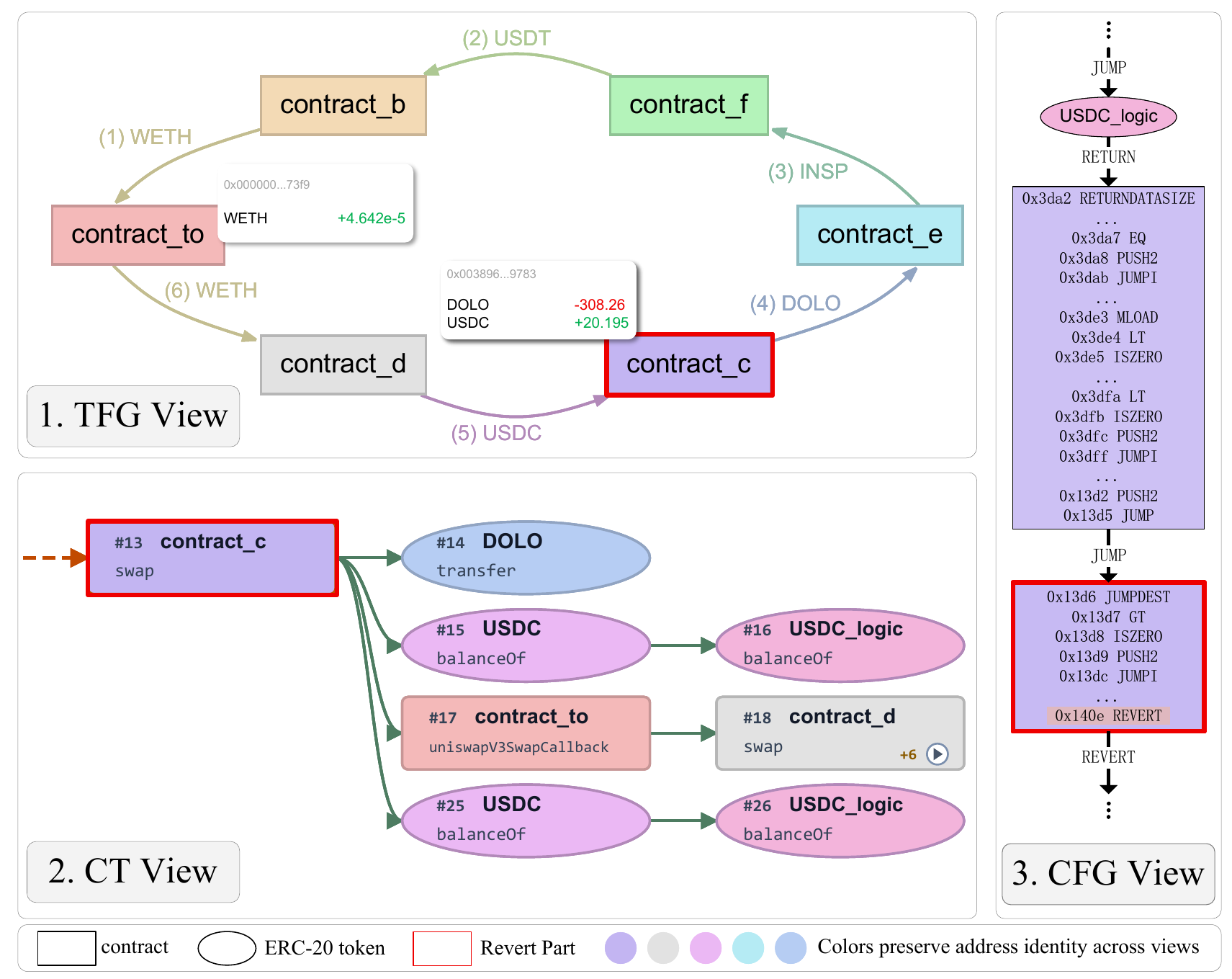}
    \caption{Analysis of a reverted arbitrage transaction. The TFG reveals the attempted cycle, the CT localizes its first failed call, and the Plain CFG identifies the executed comparison preceding the \texttt{REVERT}.}
    \label{fig:failed-tx}
\end{figure}

The TFG (Fig.~\ref{fig:failed-tx}-1) reveals an attempted cycle traversing five liquidity pools and four tokens before returning to WETH. The transaction follows a reverse-funding strategy: it first obtains an output token and then uses nested swaps to acquire the inputs owed to earlier pools. Because this long chain depends on every leg supplying the expected assets, we hypothesized that one leg failed to supply the required assets.

We examined this hypothesis through the linked views. The CT (Fig.~\ref{fig:failed-tx}-2) exposes the nested callbacks and localizes the first \texttt{REVERT} to \texttt{contract\_c}. At this point, \texttt{contract\_e} is waiting for DOLO, while \texttt{contract\_c} invokes \texttt{contract\_d} to swap WETH for the USDC needed to settle its DOLO swap. After \texttt{contract\_d} returns, \texttt{contract\_c} reverts. The Plain CFG (Fig.~\ref{fig:failed-tx}-3) further localizes the failure to the \texttt{GT} at PC \texttt{0x13d7}, whose result determines the branch leading to the \texttt{REVERT}. Together, these visual findings support the interpretation that the USDC received by \texttt{contract\_c} was insufficient as payment for the 308.26 DOLO it had transferred, narrowing further inspection from the entire cycle to this funding check.

As additional evidence, we started from the localized \texttt{GT} and inspected the raw trace (Appendix~\ref*{app:failed-tx-operands}). It compares the required post-callback USDC balance (119,127.140132) with the actual balance (119,127.136193): the latter increased by 20.194684 USDC, below the required increase of 20.198623 USDC. This confirms the insufficient-payment interpretation. The failure propagates through outer callbacks.

This case connects an attempted arbitrage path to the payment check that
caused its rollback. The reconstructed transfers explain the failed
execution, not committed asset movements.

\subsubsection*{Arbitrage Involving a Uniswap v4 Hook Without Source Code}

Uniswap v4 hooks can execute custom logic before and after a swap
\cite{uniswapv4hooks}. Thus, interacting with the verified protocol core does
not make pool-specific logic equally transparent. We analyzed the hooks
associated with the official Ethereum \texttt{PoolManager}
(\texttt{0x0000\ldots8a90}) between blocks 21,688,329 and 25,902,981. Among the
7,390 hooks with on-chain bytecode, 57.66\% lacked effectively verified source
code on Etherscan, even after accounting for proxy implementations. Recent
reports of ``toxic pools,'' including hooks whose simulated and on-chain
behavior differs, further underscore this execution-transparency gap
\cite{enso2026toxicpools}. Motivated by this issue, we selected a Uniswap v4
arbitrage transaction involving an unverified hook to demonstrate how
\systemname{} identifies arbitrage paths despite opaque pool-specific logic and
localizes hook execution for further inspection.

\begin{figure}[tb]
    \centering
    \includegraphics[width=\columnwidth]{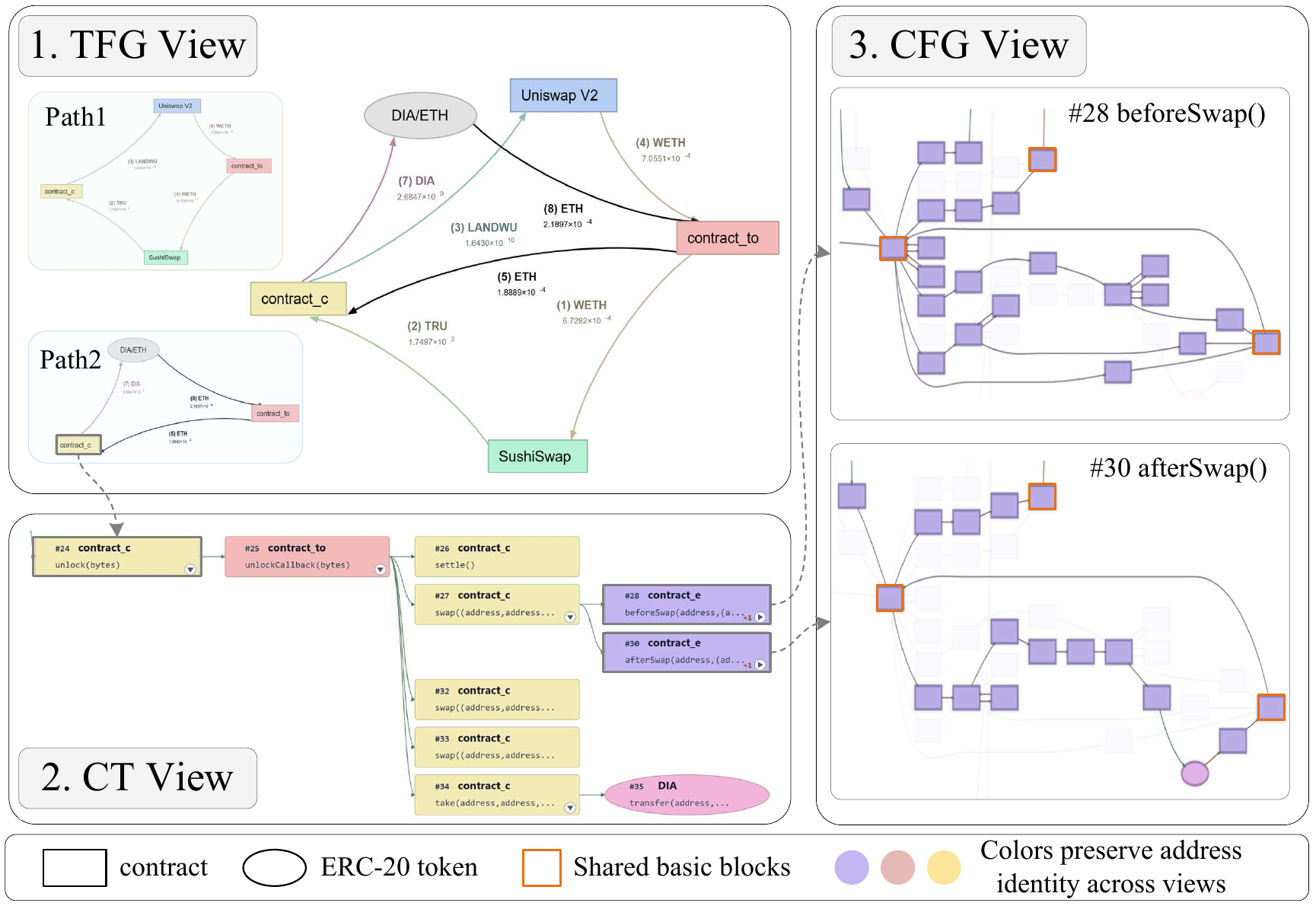}
    \caption{Analysis of a multi-path arbitrage transaction involving an unverified Uniswap v4 hook. The TFG identifies two arbitrage paths sharing the official \texttt{PoolManager}; the CT reveals the hook calls on the DIA/ETH path; and the Folded CFGs locate the key execution regions requiring further inspection.}
    \label{fig:multi-path-hook}
\end{figure}

At first glance, the intertwined flows in the TFG
(Fig.~\ref{fig:multi-path-hook}-1) suggest that the transaction may contain
multiple arbitrage paths. The automatically extracted \texttt{PATH1} passes
through three pools and realizes a WETH arbitrage for \texttt{contract\_to},
whereas \texttt{PATH2} passes through two pools and realizes a native-ETH
arbitrage for \texttt{contract\_to}. These closed cycles yield net balance increases of $3.26\times10^{-5}$ WETH on \texttt{PATH1} and $3.01\times10^{-5}$ ETH on \texttt{PATH2} for the root contract \texttt{contract\_to}, without deducting gas or other fees. \texttt{PATH1} involves LANDWU and TRU, while
\texttt{PATH2} involves DIA and native ETH, whose transfers emit no ERC-20
\texttt{Transfer} events.

Notably, both paths traverse the same official \texttt{PoolManager} contract
(\texttt{contract\_c}), although they use different \texttt{PoolId}s under
Uniswap v4's singleton architecture \cite{uniswapv4poolmanager}. On
\texttt{PATH2}, the CT (Fig.~\ref{fig:multi-path-hook}-2) shows this shared
contract invoking \texttt{contract\_e}, which has no verified source code on
Etherscan, twice: Call~\#28 executes \texttt{beforeSwap()}, and Call~\#30
executes \texttt{afterSwap()}. These calls identify \texttt{contract\_e} as the
pool's hook and locate its logic within the swap
\cite{uniswapv4hooks}.

Mapping the two calls to their Folded CFGs (Fig.~\ref{fig:multi-path-hook}-3) distinguishes the shared basic
blocks from the execution paths specific to \texttt{beforeSwap()} and
\texttt{afterSwap()}. \systemname{} thereby narrows the inspection scope to the
executed blocks and opcodes that warrant further inspection. It does not infer
the hook's complete semantics, which may require reading the full trace or
using specialized reverse-engineering tools. Thus, the unverified hook does not
prevent \systemname{} from explaining the arbitrage, while the CFGs provide a
focused starting point for optional deeper analysis.
\subsection{Expert Interviews}

\begin{figure*}[tb]
    \centering
    \includegraphics[width=\textwidth]{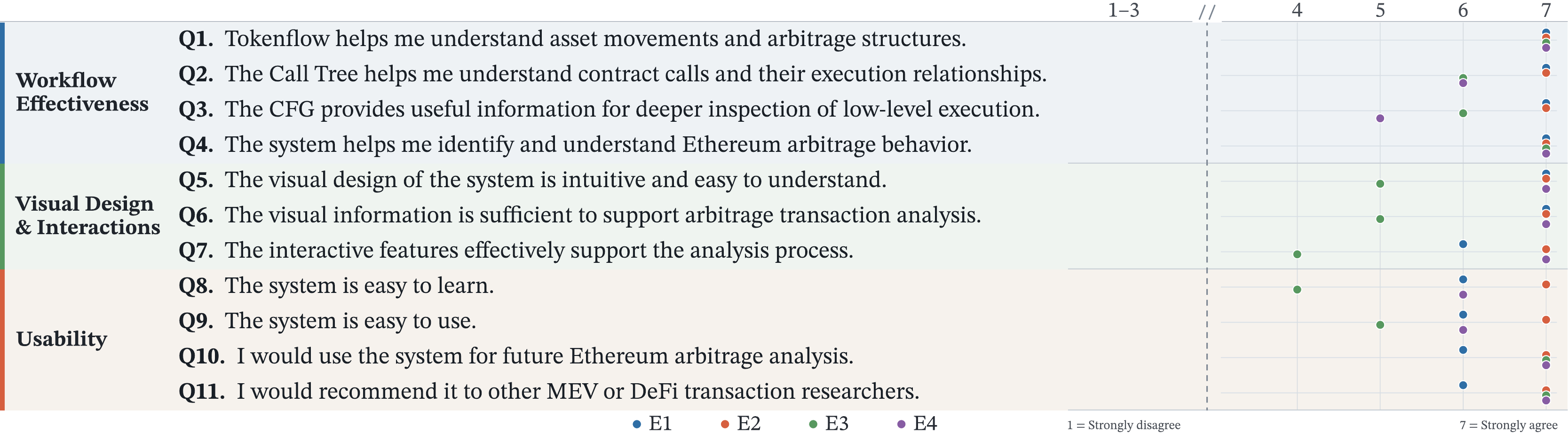}
    \caption{Expert ratings (E1--E4) on workflow, visual design, and usability. The seven-point scale runs from strongly disagree to strongly agree; the dashed separator marks the omitted 1--3 range, which received no ratings. Overlapping points indicate agreement.}
    \label{fig:likert}
\end{figure*}

\begin{table}[!htbp]
    \centering
    \caption{Expert backgrounds and requirement-elicitation participation.}
    \label{tab:expert-background}
    \begingroup
    \footnotesize
    \begin{tabular*}{\columnwidth}{@{\extracolsep{\fill}}clc@{}}
        \toprule
        ID & Background and relevant experience & RE \\
        \midrule
        E1 & Trader; 10y Ethereum/DeFi, 4y MEV & Yes \\
        E2 & Doctoral researcher; 3y Ethereum/DeFi, 2y MEV & No \\
        E3 & Researcher/practitioner; 10y Ethereum/security, 8y DeFi & Yes \\
        E4 & Master's researcher; 3y Ethereum/DeFi, 2y MEV & Yes \\
        \bottomrule
    \end{tabular*}
    \endgroup
\end{table}

In Table~\ref{tab:expert-background}, RE denotes participation in the earlier task and requirement discussions
(Section~\ref{sec:problem-characterization}). E1, E3, and E4 viewed preliminary
representations, mainly CFGs and TFGs, before the system was built;
none of the four experts had previously used \systemname{}.
All participants gave informed consent.

Each interview lasted about 80 minutes: 5 minutes on background, a 10-minute
system introduction, 45 minutes of prescribed tasks, a 5-minute questionnaire,
and 15 minutes of open exploration and discussion. The tasks covered simple
and multi-path arbitrage, failed arbitrage, and an MEV-bot attack. Open
exploration began without an assigned transaction; participants used the Block
and Transaction Exploration Views to select candidates for detailed analysis.

During the prescribed tasks, participants thought aloud about their findings
and view transitions. After the example-based introduction, the facilitator
answered interface questions and occasionally suggested a relevant view or
region, such as switching between plain and folded CFGs or locating the revert
site. E3 and E4 received such assistance in the failed transaction; after E3
could not determine the cause, the facilitator explained that one swap's actual
input-token amount was smaller than the amount required to obtain its specified
output.

We classified a finding as assisted when the facilitator suggested a view or
region or supplied an interpretation; interface-operation answers alone were
not analytical assistance. Findings not identified as assisted were obtained
independently. We conducted a structured descriptive synthesis by organizing
the recordings and worksheets by task, judgment, views and interactions, view
transitions, and assistance, and then comparing participants. Fig.~\ref{fig:likert}
reports the individual ratings on Q1--Q11; the small sample limits them to qualitative context.

\subsubsection*{Block exploration supports candidate screening.}

During open exploration, participants quickly adapted to the Block and
Transaction Exploration Views without facilitator guidance, unlike their use
of the TFG, CT, and CFG. They generally began with transactions marked by the
detector and treated its labels as starting points for verification rather
than exhaustive coverage or conclusive evidence of arbitrage. When asked only to find other transactions of interest,
they independently used darker gas encodings to prioritize transactions with
higher gas limits. E1 and E3 further inspected dark cells at later transaction
positions, expressing curiosity about why these transactions occurred
late in a block. Participants found this exploration more intuitive than the
text lists used by conventional block explorers.%

These observations support R1 by showing that
detector labels, gas-limit cues, and transaction order provided intuitive
entry points while leaving the resulting hypotheses to be verified.

\subsubsection*{The three views provide complementary analytical evidence.}

All four participants gave the maximum score to the TFG for conveying asset flows and arbitrage structure (Q1) and to overall arbitrage interpretation (Q4). The CT and CFG received lower, more varied scores (Fig.~\ref{fig:likert}), reflecting their complementary roles in explaining contract cooperation and checking execution details.

E1 and E2 highlighted the usefulness of path extraction for analyzing complex transactions containing multiple arbitrage cycles, as it allowed individual paths to be examined separately. E1 also found the petal layout more intuitive than a general force-directed layout and used the CT to connect callbacks with contract coordination when comparing cyclic and figure-eight arbitrages.

Participants consulted low-level evidence selectively. E2, whose recent research concerns symbolic execution and traces, focused on CFG construction and explored this view more extensively. The CFG thus supports deeper verification when higher-level evidence is insufficient.

\subsubsection*{Benefits and costs of cross-view coordination.}

E2--E4 reported that combining views helped them understand complex transactions. Rather than following a fixed TFG--CT--CFG progression, the experts formed an initial judgment at one level and moved to another for further evidence. For example, E1 often inferred a strategy from the TFG alone but used the TFG--CT linkage to verify call relationships in failed arbitrage. The views therefore offer complementary explanatory depths rather than a prescribed analysis path.

E3 emphasized that ``the most valuable aspect of the system is not any individual view, but the joint analysis across all three views.'' E3 also noted the resulting cognitive and learning costs of relating evidence and deciding when to switch levels. Linking a whole path at once and maintaining a history of analytical states could reduce this effort without imposing a fixed workflow.

\subsubsection*{Future challenges raised by the experts.}

E1, E2, and E4 situated the system within the broader challenge of MEV visibility. Execution traces expose unverified or reverted behavior that source- and event-based analyses miss, but not a bot's off-chain search. \systemname{} can infer the executed strategy, not abandoned routes or the private signals that prompted it.

\section{Discussion}
\label{sec:6}

This section examines how far the trace-based approach can be trusted. We
measure the reliability of asset-flow reconstruction and examine a set of
transactions whose emitted events report transfers never performed. We then
discuss what the multi-level design contributes to explaining an arbitrage,
and where the approach generalizes beyond arbitrage and where it does not.

\subsection{Reliability of Trace-Based Asset-Flow Reconstruction}
\label{sec:asset-flow-reconstruction-reliability}

Because the TFG and its visual analysis depend on reconstructed asset transfers, we use token events extracted from transaction receipts as references to assess whether our opcode-based reconstruction recovers regular ERC-20 transfers under independently observable conditions. Across 25 consecutive Ethereum blocks (25{,}917{,}521--25{,}917{,}545), 5{,}894 of 5{,}963 transactions succeeded. We evaluate the 3{,}389 with reference events. Matches require the same transaction, token contract, sender, recipient, and amount.

Receipt events do not correspond one-to-one with actual balance changes, so we
report results under cumulative, progressively narrower scopes. Events without supporting storage operations are removed from the reference set alone, since a state-change-based method does not produce them in the first place. Zero-value events are also removed only from the reference set because they move no assets and therefore produce no meaningful TFG edges. Mint and burn events are removed from both sides because receipts typically encode them through the zero address, whereas our method infers them from unmatched balance changes, making sender--recipient matching semantically inconsistent.

\begin{table}[H]
    \caption{Event-level asset-flow reconstruction accuracy.}
    \label{tab:asset-flow-accuracy}
    \centering
    \footnotesize
    \setlength{\tabcolsep}{2.5pt}
    \renewcommand{\arraystretch}{1.08}
    \begin{tabular}{@{}p{0.48\columnwidth}rccc@{}}
        \toprule
        \textbf{Evaluation scope} & \textbf{Refs.} & \textbf{P (\%)} & \textbf{R (\%)} & \textbf{F1 (\%)} \\
        \midrule
        All token events              & 15,302 & 88.37 & 81.56 & 84.83 \\
        Excluding no-storage events   & 14,344 & 88.37 & 87.00 & 87.68 \\
        Further excluding zero-value events & 13,008 & 88.37 & 95.94 & 92.00 \\
        Further excluding detected Mint/Burn & 11,064 & \textbf{97.95} & \textbf{96.32} & \textbf{97.13} \\
        \bottomrule
    \end{tabular}
\end{table}

Recall rises when no-storage and zero-value events are excluded. Precision improves after excluding mint and burn operations, whose inconsistent sender--recipient representations hinder direct matching. These exclusions define a comparable evaluation scope; they do not establish reconstruction accuracy for the excluded operations. Within this scope, the F1 score of 97.13\% supports the reliability of regular ERC-20 transfer recovery as a basis for visual analysis. ERC-20 specifies an external interface rather than an internal storage layout. Our balance-slot identification covers the widely adopted OpenZeppelin~\cite{openzeppelin} pattern but may miss tokens using alternative storage schemes.

\subsection{Event--State Mismatch in Suspicious Token Behavior}

The first exclusion step in \autoref{tab:asset-flow-accuracy} removes reference events that have no supporting storage operations. Inspecting them reveals a
class of event--state discrepancies worth reporting on its own.

In 23 successful transactions, 12 token contracts emitted 958 non-zero
\texttt{Transfer} events whose executions contained no corresponding storage operation and produced no account-balance change, accounting for 6.26\% of all reference events. The receipt of transaction \texttt{0xf898...54fb}, for instance, records 501 \texttt{Transfer} events emitted by the unverified Watt2Trade (WATTOIN) contract \texttt{0x5eef...97f7}, while its execution trace contains no
\texttt{SLOAD} or \texttt{SSTORE} operation at all. The reported transfers therefore left no persistent state behind. Whatever the contract's purpose, its receipt describes activity that its execution does not support.

Such event--state discrepancies pose a potential risk for event-based
arbitrage detection: unsupported transfers could form apparent asset-flow
cycles that were never executed.

\subsection{Multi-Level Visualization for Arbitrage Explanation}

The cases illustrate two complex analytical tasks: separating paths with positive pre-fee returns involving an unverified hook and tracing a failed attempt to its payment check. TFG cycle extraction and the petal layout reduce manual path decomposition while retaining loss-making attempts for inspection. CT subtree folding reduces the call structure to inspect, while CFG folding groups local computations and preserves state-changing steps. Cross-level mappings narrow the search to calls and instructions underlying selected transfers.

These mechanisms reduce navigation effort but leave semantic interpretation to the analyst. Computed values still require raw-trace inspection because the CFG omits stack values. Analysts must also organize evidence across views and decide when to drill down, a learning cost noted in the expert study.

\subsection{Generalizability, Limitations, and Future Directions}

\subsubsection*{Generalizability}

The current arbitrage-path search, cycle identification, and profit assessment are specific to cyclic atomic arbitrage, but the underlying ordered asset events, call tree, dynamic CFG, and trace-step mappings describe any Ethereum transaction. With different high-level pattern rules, the same framework could support investigations of liquidations and attacks, protocol validation such as Uniswap v4 hooks, and suspicious token behavior such as unsupported Transfer events.

Generalizing to sandwich attacks, some forms of front-running, and cross-transaction liquidations requires block-level analysis of transaction order and combined state changes. Future work could extend the abstractions accordingly, combining transaction order, participant relationships, and shared state before transaction-level inspection.

\subsubsection*{Limitations}

First, our reconstruction rests on assumptions about how contracts are
implemented. Asset-flow recovery relies on conventional balance mappings, so
tokens that keep balances in other ways, such as internal-share accounting or rebasing, may not be fully covered. Treating every unmatched change as a
potential mint or burn further obscures distinctions involving wrapping.
Semantic reconstruction has a different limit. Function signatures and
control-flow topology offer cues rather than definitions, and a dynamic CFG
covers only the path the analyzed transaction exercised. Future work could
recognize a wider range of storage patterns and draw on data flow and call
context to sharpen these interpretations, while keeping each one mapped back to the trace so that analysts can check it.

Second, complete execution traces are costly to process and display. Our two
case studies contain 28--32 thousand trace steps (90--96 MiB), 30--42 calls,
and 6.5--8.3 thousand static basic blocks. Local preprocessing took 2.4–2.7 s, and the slowest individual view rendered within 0.70 s, making folding and on-demand inspection practical at this scale. Across 500 measured
transactions, however, the two largest traces contain 0.82--0.96 million
steps: preprocessing requires 83--204 s and visualization 49--150 s. Although
the Folded CFG remains smaller and faster to render than the Plain CFG,
initial loading and visual density hinder practical analysis at this scale. Appendix~\ref*{app:performance}
reports the measurement protocol, stage-level timings, and full scaling
results. Such traces require incremental processing, progressive rendering, and focused drill-down.

These timings measure initial processing and rendering, not subsequent interaction. Once loaded, selection and linked highlighting reuse precomputed trace-step mappings; highlighting and interactive collapse/expand operations update the existing graph without repeating trace reconstruction. These operations remained responsive in our use, but we did not separately measure their latency or establish response-time bounds across transaction sizes.

Third, our evaluation is narrow in scope. The interviews involved four experts with blockchain backgrounds and therefore do not reflect how analysts with other levels of experience would work, and the reconstruction evaluation covers a single range of consecutive blocks. Prior familiarity with these representations may have influenced three experts' evaluations. Studies with analysts of varied experience and more block ranges would show how far these results carry, and comparisons with a variant without cross-view linking would isolate its benefit.

\section{Conclusion}
\label{sec:7}

We present \systemname{}, a visual analytics system that reconstructs cyclic
atomic-arbitrage behavior from opcode-level traces without requiring source
code, ABIs, or events. Its coordinated Token Flow Graph, Call Tree, and Control
Flow Graph connect asset flows with contract interactions and opcode execution,
enabling analysts to check economic interpretations against execution evidence.
These capabilities support complex analytical tasks, including explaining a
reverted arbitrage attempt through its failed payment check and separating
multiple arbitrage paths involving an unverified hook.

Case studies, expert interviews, and an event-level reconstruction evaluation
provide complementary evidence of the system's analytical utility and
reconstruction reliability. The latter covers 3,389 transactions, with an F1
score of 97.13\% for regular ERC-20 transfers within the evaluated scope. It
also reveals token contracts, including an unverified one, whose
\texttt{Transfer} events lack corresponding state changes. This illustrates how recovering asset behavior independently of source code and events helps examine opaque executions and verify transfers.

Future work could extend the trace abstractions to block-level analysis, linking inter-transaction strategies to individual executions.\label{end:maintext}

\Needspace{15\baselineskip}
\acknowledgments{%
  This work is supported by the National Natural Science Foundation of China (NSFC No. 62472099),
  Fundamental and Interdisciplinary Disciplines Breakthrough Plan of the Ministry of Education of China (No. JYB2025XDXM904),
  AI for Science Program, Shanghai Municipal Commission of Economy and Informatization (Grant No.2025-GZL-RGZN-BTBX-02028).
  We also acknowledge support for this interdisciplinary research
  from the Denghui Program under the Fudan Undergraduate Research
  Opportunities Program (FDUROP; Project No. 258001).

  We sincerely thank Jiahui Cui, Shouhao Wang, and Liang Wen for their
  valuable insights into the challenges and real-world needs of blockchain
  transaction analysts. Their feedback greatly strengthened this work.
}

\clearpage
\appendix
\raggedbottom
\section{Operand Provenance for Case 1}
\label{app:failed-tx-operands}

\begin{table}[H]
    \centering
    \caption{Key executed operands at the Case 1 reverting \texttt{GT}.}
    \label{tab:failed-tx-operand-provenance}
    \setlength{\tabcolsep}{2pt}
    \renewcommand{\arraystretch}{1.02}
    \resizebox{\columnwidth}{!}{%
    \begin{tabular}{@{}rllrl@{}}
        \toprule
        \textbf{Step} & \textbf{Op.} & \textbf{Hexadecimal computation} & \textbf{Decimal (USDC)} & \textbf{Meaning} \\
        \midrule
        18653
        & \texttt{ADD}
        & \texttt{0x133482b+0xecb4=0x13434df}
        & $20.198623$
        & Required payment \\

        20694
        & \texttt{SLOAD}
        & \texttt{0x1bbb53b245}
        & $119{,}106.941509$
        & Pre-callback balance \\

        26748
        & \texttt{SLOAD}
        & \texttt{0x1bbc87d7c1}
        & $119{,}127.136193$
        & Actual balance \\

        26874
        & \texttt{ADD}
        & \texttt{0x1bbb53b245+0x13434df=0x1bbc87e724}
        & $119{,}127.140132$
        & Required balance \\

        26888
        & \texttt{GT}
        & \texttt{0x1bbc87e724>0x1bbc87d7c1}
        & ---
        & Constraint unsatisfied \\

        ---
        & ---
        & \texttt{0x1bbc87d7c1-0x1bbb53b245=0x134257c}
        & $20.194684$
        & Actual payment \\

        \bottomrule
    \end{tabular}
    }
\end{table}

Table~\ref{tab:failed-tx-operand-provenance} isolates the key executed logic
that triggers the Case 1 revert: the actual USDC payment (20.194684) falls
below the required payment (20.198623), so the post-callback balance violates
the payment constraint.

\section{Scalability and Performance Measurements}
\label{app:performance}

The 500-transaction benchmark ran on an Ubuntu host with two Intel Xeon
Silver 4210R CPUs (20 cores, 40 threads total), approximately 512~GB RAM,
and headless Chrome, using a private-LAN Ethereum mainnet Geth RPC endpoint.
From blocks 25{,}728{,}720--25{,}728{,}756 (inclusive), 613 transactions
had at least three standard ERC-20 \texttt{Transfer} events. Excluding 93
with fewer than three value-moving edges in their full, untrimmed TFGs,
four trace-fetch failures, and four analysis failures left 512; we uniformly
sampled 500 without replacement (seed 20261106).

We use trace-step count, $N$, as workload size because it
captures the instruction-level input shared by all processing stages and views;
call and basic-block counts are specific to individual abstractions, while file
size also depends on serialization. After one warm-up, we record three local
processing and browser runs per transaction and use the transaction-level
median. We fit $\log(T)=k\log(N)+b$ with HC3 heteroskedasticity-robust standard
errors. Case 1 and Case 2 are contextual markers, not members of the
500-transaction corpus, and are excluded from every fit.

For the 500-transaction corpus, Trace fetch is the separately recorded RPC acquisition time and is excluded
from local processing. Processing total is one directly measured wall-clock
interval from cached-trace parsing through completion of all local artifacts;
it includes trace parsing, TFG/CT/CFG construction, cycle detection, artifact
generation, and orchestration, rather than the sum of the reported stage
medians. Browser all-views rendering spans the first of the four view requests
through visible completion of all four views, while browser CFG ends when both
Folded and Plain CFGs are visible. Page ready instead spans page initialization
through visible completion of all four views and therefore includes UI setup.
The view requests overlap, so their latencies are not added. $^{\dagger}$For C1/C2,
archived single-run processing timings combine acquisition and standardization
under Trace fetch. Processing totals sum recorded local phases excluding that
inseparable phase, differing in scope and measurement method from corpus totals.
Browser timings are medians of three fresh runs.

These browser measurements cover initial rendering only. Subsequent selection, linked highlighting, and interactive collapse/expand latency was not separately measured.

\begin{table}[H]
    \centering
    \caption{Representative and extreme transaction timings (seconds).}
    \label{tab:performance-scale}
    \fontsize{5.5}{6.2}\selectfont
    \setlength{\tabcolsep}{0.35pt}
    \renewcommand{\arraystretch}{1.10}

    \begin{tabular*}{\columnwidth}{@{\extracolsep{\fill}}lrrr@{\hspace{1pt}}rrrr@{\hspace{1pt}}rrrr@{}}
        \toprule
        & \multicolumn{2}{c}{\textbf{Trace}} & \textbf{Trace fetch} &
        \multicolumn{4}{c}{\textbf{Local processing}} &
        \multicolumn{4}{c}{\textbf{Browser visualization}} \\
        \cmidrule(lr){2-3}\cmidrule(lr){4-4}\cmidrule(lr){5-8}\cmidrule(l){9-12}
        \textbf{ID} & \textbf{Steps} & \textbf{Blocks} & \textbf{Time} &
        \textbf{TFG} & \textbf{CT} & \textbf{CFG} & \textbf{Total} &
        \textbf{TFG} & \textbf{CT} & \textbf{CFG} & \textbf{Page ready} \\
        \midrule
        S1 & 2{,}926 & 1{,}990 & 0.304 & 0.001 & 0.001 & 0.164 & 0.345 & 0.208 & 0.114 & 0.221 & 0.476 \\
        S2 & 3{,}587 & 1{,}215 & 3.027 & 0.001 & 0.002 & 0.124 & 0.339 & 0.232 & 0.104 & 0.237 & 0.481 \\
        C1 & 28{,}443 & 8{,}262 & 5.150$^{\dagger}$ & 0.009 & 0.014 & 1.800 & 2.699$^{\dagger}$ & 0.255 & 0.137 & 0.426 & 0.727 \\
        C2 & 31{,}582 & 6{,}483 & 5.462$^{\dagger}$ & 0.011 & 0.019 & 1.497 & 2.392$^{\dagger}$ & 0.250 & 0.142 & 0.690 & 0.954 \\
        L2 & 823{,}957 & 1{,}315 & 44.556 & 0.989 & 0.360 & 16.922 & 82.575 & 21.700 & 0.674 & 49.078 & 49.316 \\
        L1 & 958{,}340 & 25{,}884 & 35.017 & 0.650 & 0.388 & 94.871 & 204.095 & 10.149 & 0.489 & 150.382 & 150.599 \\
        \bottomrule
    \end{tabular*}
\end{table}

\begin{figure}[!t]
    \centering
    \includegraphics[width=\columnwidth]{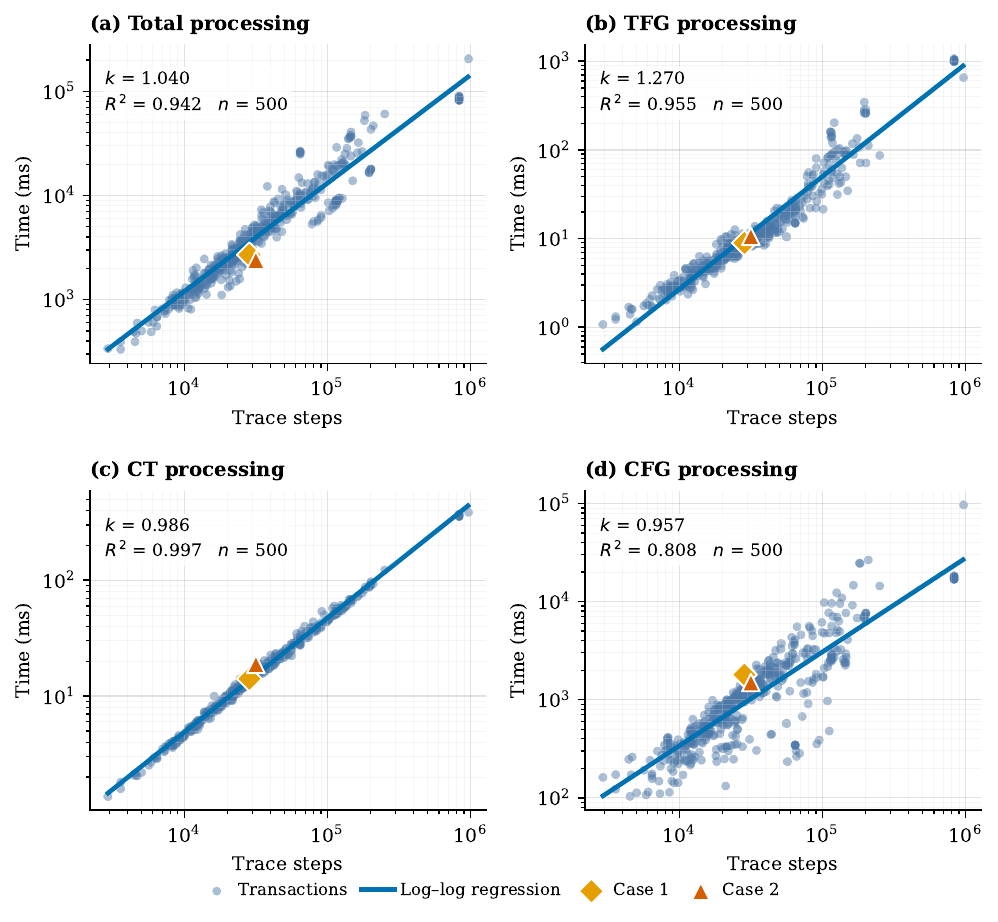}
    \caption{Local-processing scaling with trace steps.}
    \label{fig:processing-scaling}
\end{figure}

\begin{figure}[!t]
    \centering
    \includegraphics[width=\columnwidth]{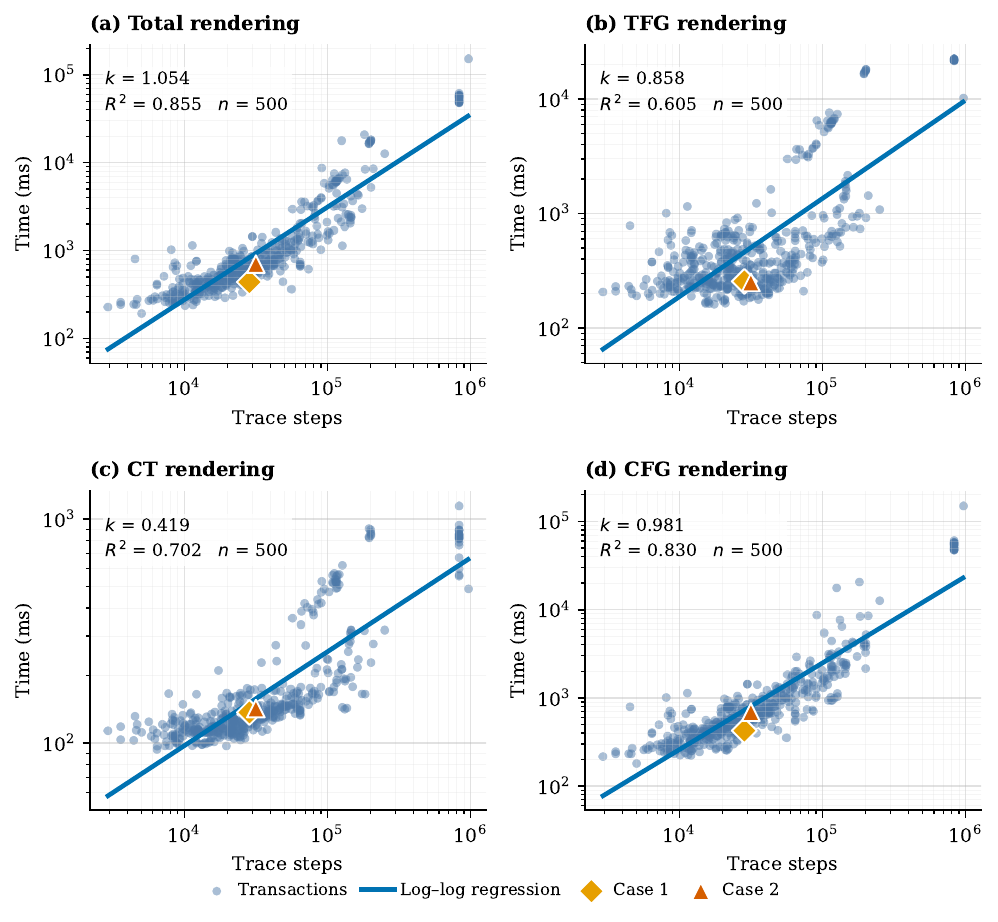}
    \caption{Browser-visualization scaling with trace steps.}
    \label{fig:rendering-scaling}
\end{figure}

The cached raw RPC traces occupy 2.25/2.47~MiB for S1/S2 and
3{,}327.91/1{,}280.91~MiB for L1/L2. The archived standardized traces for
C1/C2 occupy 90.40/96.08~MiB, but the different serialization prevents a
direct storage-overhead comparison. The corresponding workload range spans
2{,}926--958{,}340 trace steps, 7--901 calls, and 1{,}215--25{,}884 static
basic blocks. Blocks denotes the total number of static basic blocks obtained
by partitioning the bytecode of the contracts involved in each transaction.
Specifically, S1/S2 contain 7/8 calls, C1/C2 contain 30/42,
and L1/L2 contain 219/901.

CFG construction is the largest of the three reported processing stages for
all six transactions, but Total also includes cached-trace parsing, artifact
generation, cycle detection, and orchestration. For L1/L2, parsing takes
37.607/21.418~s and artifact generation 69.996/42.791~s, showing that the
extreme local cost arises from both CFG construction and the
parsing-and-artifact pipeline.

Page initialization and request setup add about 0.2--0.3~s beyond the
slowest view. This overhead matters at small scales, whereas CFG layout
dominates page-ready latency for L1/L2. The case-study pages become ready
within 0.954~s.

Five fitted exponents are near linear ($k=0.957$--$1.054$), including local
total, all-views rendering, and CFG processing and rendering. CT rendering is
closest to square-root growth ($k=0.419$), TFG rendering is sublinear
($k=0.858$), and TFG processing is superlinear ($k=1.270$) but remains below
1~s for L1/L2. These empirical exponents describe the measured range, not
asymptotic complexity guarantees.

\end{document}